\documentclass[aps,prl,reprint,superscriptaddress,amsmath,amssymb]{revtex4-2}
\usepackage{graphicx}
\usepackage{xcolor}
\definecolor{contact}{rgb}{0.65,0,0.2}
\usepackage[colorlinks=true,linkcolor=contact,citecolor=blue,urlcolor=contact,
  pdfauthor={Ning Sun},pdftitle={Charge-Conserving Full Eigenstate Thermalization Hypothesis}]{hyperref}

\newcommand{\topic}[1]{\par\textcolor{blue}{\textit{#1.}---}}

\begin{document}

\title{Charge-Conserving Full Eigenstate Thermalization Hypothesis}
\author{Ning Sun}
\thanks{\href{mailto:ningsun.atom@gmail.com}{Contact author: ningsun.atom@gmail.com}}
\affiliation{Department of Physics, Fudan University, Shanghai 200438, China}
\affiliation{Department of Physics, The University of Hong Kong, Hong Kong, China}

\begin{abstract}
Understanding thermalization in isolated quantum systems is a central problem in modern physics. The eigenstate thermalization hypothesis (ETH) provides a standard prescription by describing the matrix elements of observables in energy eigenstates microscopically. Whereas the standard ETH accounts for only one- and two-point statistics, the recently developed full ETH extends the ansatz to all higher-order correlations, which are organized by non-crossing partitions and expressed through free cumulants. However, these developments have largely assumed energy to be the only conserved quantity, leaving systems with additional symmetry without a comparable description. 
In this Letter, we formulate the charge-conserving full ETH for chaotic systems with a global $U(1)$ symmetry. We propose an ansatz for products of charge-changing matrix elements and derive its entropy scaling and leading factorization rules within a symmetry-preserving Haar ensemble. The resulting framework organizes multitime correlation functions through charge-resolved free cumulants. 
Interestingly, charge conservation gives rise to an intrinsic distinction between different operator orderings, which is absent in the usual full ETH.
As examples, we show how to relate real observables to the charge-resolved free cumulants. To demonstrate, we further numerically validate the theory with a nonintegrable XXZ spin model and a $U(1)$-conserving random circuit. Our results thus provides a general theoretical framework for characterizing higher-order correlations in charge-conserving systems, and pave the way for understanding thermalization in systems with more general symmetries.
\end{abstract}

\maketitle

How reversible quantum dynamics gives rise to thermal behavior is a central question in modern quantum many-body physics~\cite{DAlessio2016,Deutsch2018}. The eigenstate thermalization hypothesis (ETH)~\cite{Deutsch1991,Srednicki1994,Rigol2008} offers a widely accepted explanation by describing the matrix elements of local operators in the energy eigenbasis in terms of smooth thermodynamic functions and pseudorandom fluctuations~\cite{Srednicki1996,Srednicki1999}. 
Within the standard ETH ansatz, diagonal matrix elements of local observables approach their microcanonical expectation values at the corresponding energies~\cite{Beugeling2014,Kim2014}, whereas off-diagonal elements behave as random variables whose variances are exponentially suppressed by the extensive many-body entropy $e^{-S}$~\cite{Feingold1986,Beugeling2015,Mondaini2017}. This random-matrix structure accounts for both the emergence of local equilibrium and the washing out of memory of the initial state~\cite{Reimann2008,Linden2009}. The picture is closely related to typicality arguments~\cite{Goldstein2006,Popescu2006} and its predictions and limits have been explored extensively in numerical~\cite{Rigol2009,Pal2010,Turner2018} and experimental studies of thermalizing and nonthermalizing dynamics~\cite{Kinoshita2006,Trotzky2012,Schreiber2015,Kaufman2016,Bernien2017}.

\begin{figure}[!tbp]
  \centering
  \includegraphics[width=\columnwidth]{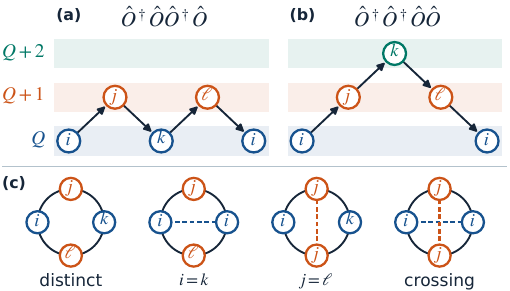}
  \caption{\label{fig:paths}Schematic illustration of the CCFETH.
  (a),(b) Charge sectors involved in the four-point functions of $\hat O=\hat\sigma_u^+$ and $\hat O^\dagger$ for two different operator orderings.
  The indices are read from left to right in the matrix product, with the time arguments omitted.
  (c) The four possible choices of eigenstate indices in (a).
  Vertices of the same color belong to the same charge sector.
  A dashed line connects two occurrences of the same eigenstate.
  }
\end{figure}

However, the standard ETH does not fully account for higher-order correlation functions~\cite{Chan2019,Murthy2019,Richter2020,Wang2022,Hahn2024} since all higher-order cumulants vanishes for Gaussian random variables beyond second-order. 
Recently, the full ETH was proposed to completely characterize those nontrivial higher-order correlations by formulating ans\"atze directly in terms of the product of matrix elements of local observables~\cite{Foini2019,Pappalardi2022}. 
The first ansatz reads
\begin{equation}
\label{eq:full-eth}
  \overline{O_{i_1i_2}O_{i_2i_3}\cdots O_{i_qi_1}}
  \simeq e^{-(q-1)S(E^+)}F^{(q)}(e^+,\vec\omega),
\end{equation}
where $O_{ij}=\langle i|\hat O|j\rangle$ and $i_1,\ldots,i_q$ label distinct eigenstates.
The overline denotes averaging within narrow energy windows.
Here, $S(E^+)$ is the thermal entropy at the mean energy $E^+=\sum_{a=1}^q E_{i_a}/q$.
$F^{(q)}$ depends smoothly on the energy density $e^+=E^+/N$ and the $q-1$ independent frequencies $\omega_a=E_{i_a}-E_{i_{a+1}}$, with $N$ the system size.
For two cyclic products sharing only the index $i_1$, the second ansatz gives the factorization~\cite{Foini2019,Pappalardi2022,Vallini2026}
\begin{equation}
\label{eq:full-eth-factorization}
  \begin{aligned}
    &\overline{O_{i_1i_2}\cdots O_{i_ri_1}\,O_{i_1i_{r+1}}\cdots O_{i_qi_1}}\\
    &\quad\simeq
    \overline{O_{i_1i_2}\cdots O_{i_ri_1}}\,
    \overline{O_{i_1i_{r+1}}\cdots O_{i_qi_1}}.
  \end{aligned}
\end{equation}
Here, $2\leq r<q$ and $\simeq$ denotes equality to leading order in the thermodynamic limit.
Applying these ans\"atze to multipoint correlation functions yields the moment-cumulant relation of free probability theory, in which products of free cumulants are summed over non-crossing partitions~\cite{Speicher1997,Nica2006,Pappalardi2022}.
The full ETH has also been tested numerically in various quantum spin models~\cite{Pappalardi2025,Fritzsch2025,Zhang2026,Pathak2026}, and been generalized to quantum many-body scar systems~\cite{Sun2026}. 

Nevertheless, previous studies of the full ETH considers only systems without additional symmetry constraint or restricted to a single symmetry sector~\cite{Pappalardi2025,Zhang2026,Pathak2026}, in which case the energy is the only conservation quantity. 
In quantum many-body systems, a global $U(1)$ symmetry naturally arises from the conservation of particle number or total magnetization~\cite{SantosRigol2010,Friedman2019,Chang2025}.
Although the standard ETH has been generalized to such case~\cite{LeBlondRigol2020,Belin2022}, a systematic understanding of how charge conservation affects their higher-order correlations is still lacking.
Actually, in the presence of charge conservation, there is intrinsic structural distinction for the higher-order multipoint functions that is absent in the two-point functions or without symmetry constraint, which has not been addressed.
For example, consider a spin-$1/2$ chain in which the total magnetization $Q$ is conserved.
For the local density $\hat n_j=(1+\hat\sigma_j^z)/2$, one can directly apply Eqs.~\eqref{eq:full-eth} and \eqref{eq:full-eth-factorization} within each charge sector~\cite{SantosRigol2010,Zhang2026}.
However, all the matrix elements of $\hat\sigma_j^\pm$ within the same sector vanish identically.
Interestingly, since $1-\hat n_j=\hat\sigma_j^-\hat\sigma_j^+$, the density autocorrelation function in the $Q$ sector can also be expressed in terms of a four-point function of $\hat\sigma_j^\pm$, involving matrix elements between the $Q$ and $Q+1$ sectors [see Fig.~\ref{fig:paths}(a)].

In this Letter, we propose the charge-conserving full ETH (CCFETH) to systematically establish the framework for characterizing arbitrary-order correlations of a system with charge conservation.
Using typicality arguments, we establish the entropy scaling and factorization properties of products of these matrix elements within a symmetry-preserving Haar ensemble.
We formulate the CCFETH ansatz unifying both the usual full ETH in the absence of additional symmetry constraints and its generalization to systems with charge transfer between different symmetry sectors.
We further show that a multipoint correlation function evaluated in a given charge sector generally involves free cumulants of different charge sectors.
In developing the framework, we reveal distinct structures in the decomposition of multipoint functions in the presence of charge conservation, which is intrinsically different from previous usual full ETH studies that without symmetry constraint. 
In addition, we perform numerical simulations of a nonintegrable XXZ spin chain and a $U(1)$-conserving random circuit and find good agreement with our theoretical predictions.
Our results provide a unified framework for understanding higher-order correlations and information dynamics in systems with the U(1) symmetry, and pave the way for that of systems with general symmetries.

\topic{CCFETH ans\"atze}
Consider a Hamiltonian $\hat H$ with a conserved charge $\hat Q$, i.e., $[\hat H,\hat Q]=0$.
We label the simultaneous eigenstates of $\hat H$ and $\hat Q$ by $|i\rangle$, with eigenenergies $E_i$ and charges $Q_i$, respectively.
For local operators $\hat O_a$ carrying definite charges $m_a$, we have $[\hat Q,\hat O_a]=m_a\hat O_a$.
Consequently, $(O_a)_{ij}=\langle i|\hat O_a|j\rangle$ vanishes unless $Q_i-Q_j=m_a$.
The first CCFETH ansatz writes
\begin{equation}
\label{eq:ccfeth}
  \begin{aligned}
    &\ell_q(\vec E,\vec Q;\vec O)
    \equiv \overline{(O_1)_{i_1i_2}(O_2)_{i_2i_3}\cdots(O_q)_{i_qi_1}}\\
    &\quad=\Delta_{\vec Q,\vec m}\,e^{-(q-1)S_{\rm av}}
    \big[F_{\vec O}^{(q)}(e^+,\nu^+;\vec\omega,\vec m)+o(1)\big],
  \end{aligned}
\end{equation}
where $i_1,\ldots,i_q$ label distinct eigenstates, $\Delta_{\vec Q,\vec m}=\prod_{a=1}^q\delta_{Q_{i_a}-Q_{i_{a+1}},m_a}$, and $S_{\rm av}=\frac1q\sum_{a=1}^q S(E_{i_a},Q_{i_a})$ is the average entropy.
Here,~$\vec E$, $\vec Q$, and $\vec O$ denote the energies, charges, and operators in cyclic order.
The overline denotes averaging within narrow energy windows at fixed charges and with the same pattern of repeated indices.
For given charge transfers $\vec m$, $F_{\vec O}^{(q)}$ depends smoothly on $e^+$, the mean charge density $\nu^+=Q^+/N$, with $Q^+=\sum_a Q_{i_a}/q$, and $\vec\omega$.
Notice that $\Delta_{\vec Q,\vec m}$ fixes all intermediate charges for given $Q_{i_1}$ and $\vec m$, and vanishes unless $\sum_a m_a=0$.
For $m_1=\cdots=m_q=0$, we recover the usual full ETH within a given charge sector~\cite{Foini2019,Pappalardi2022}.
For $q=2$ and $\hat O_1=\hat O_2^\dagger=\hat O$, Eq.~\eqref{eq:ccfeth} reduces to the charged ETH ansatz for $\overline{|O_{i_1i_2}|^2}$~\cite{Belin2022}.

For the case with repeated indices, grouping equal indices gives a partition $\rho$ of $1,\ldots,q$.
For a non-crossing partition with $v$ distinct eigenstates, 
the second CCFETH ansatz writes,
\begin{equation}
\label{eq:ccfeth-factorization}
  \begin{aligned}
    &\overline{(O_1)_{i_1i_2}(O_2)_{i_2i_3}\cdots(O_q)_{i_qi_1}}_{\rho}\\
    &\quad=\prod_{c\in\mathrm{cycles}(\alpha_\rho^{-1}\gamma)}
       \ell_{q_c}(\vec E_c,\vec Q_c;\vec O_c)
       +o\big(e^{-(v-1)S_*}\big).
  \end{aligned}
\end{equation}
Here, $S_*=S(E_{i_1},Q_{i_1})$, $\gamma=(1\,2\cdots q)$, and $\alpha_\rho$ cyclically permutes the positions in each block of $\rho$ in increasing order.
Cutting the cyclic product at the repeated indices gives the simple loops $c$ of length $q_c$~\cite{Pappalardi2022,Vallini2026}.
The charge transfers in each loop separately sum to zero, i.e., $\sum_{a\in c}m_a=0$.
Each $\ell_{q_c}$ is given by Eq.~\eqref{eq:ccfeth} with its own mean energy, mean charge, and average entropy.
For example, the four-point function in Fig.~\ref{fig:paths}(a) allows two factorizations, corresponding to $i=k$ and $j=\ell$ [see Fig.~\ref{fig:paths}(c)].
However, in Fig.~\ref{fig:paths}(b), $Q_i=Q$ and $Q_k=Q+2$, and only $j=\ell$ allows a factorization.
In this case, $\alpha_\rho^{-1}\gamma=(1\,4)(2\,3)$, and the two loops have different mean charges $Q+1/2$ and $Q+3/2$, respectively [see Appendix~\ref{app:cycles} of the End Matter].

We now justify the two CCFETH ans\"atze using typicality arguments~\cite{SM}.
We assume that the eigenstates form a Haar-random basis independently in each energy window of each charge sector~\cite{FoiniRotation2019,Vallini2026}.
Denote the projector onto the window of $|i_a\rangle$ by $\hat P_a$ and its dimension by $D_a$.
For $q$ different windows, averaging each $|i_a\rangle\langle i_a|$ gives $\hat P_a/D_a$.
Consequently, $\ell_q=\mathrm{Tr}(\hat P_1\hat O_1\cdots\hat P_q\hat O_q)/(D_1\cdots D_q)$.
For fixed $q$ and finite energy and charge transfers in the bulk of the spectrum, all $D_a$ are of order $e^{S_{\rm av}}$.
The trace is at most of order $e^{S_{\rm av}}$ for bounded local operators, giving the scaling in Eq.~\eqref{eq:ccfeth}.
When distinct eigenstates belong to the same window, each additional trace in the Weingarten expansion~\cite{Collins2006} is accompanied by at least one factor of $e^{-S_{\rm av}}$.
Therefore, it exhibits the entropy scaling in Eq.~\eqref{eq:ccfeth}.

Interestingly, the correction to Eq.~\eqref{eq:ccfeth-factorization} for Fig.~\ref{fig:paths}(b) is directly related to the average with four distinct indices.
For $|j\rangle$ and $|\ell\rangle$ in the same window of dimension $D$, the unitary Haar average gives
\begin{equation}
  \begin{aligned}
    &\overline{|O_{ji}|^2|O_{kj}|^2}
     -\overline{|O_{ji}|^2}\,\overline{|O_{kj}|^2}\\
    &\qquad=\frac{D-1}{D}\,
     \overline{O_{ji}^*O_{kj}^*O_{k\ell}O_{\ell i}},\qquad j\ne\ell.
  \end{aligned}
  \label{eq:ccfeth-correction}
\end{equation}
According to Eq.~\eqref{eq:ccfeth}, the right-hand side is of order $e^{-3S_*}$, while the factorized contribution is of order $e^{-2S_*}$.
More generally, since $\sum_c(q_c-1)=v-1$, the product in Eq.~\eqref{eq:ccfeth-factorization} is of order $e^{-(v-1)S_*}$ for finite entropy differences.
The Haar average gives a correction of order $e^{-vS_*}$.
For crossing diagrams [Fig.~\ref{fig:paths}(c)], the Haar average itself is $O(e^{-vS_*})$, and the contribution to the normalized trace is $O(e^{-S_*})$ after summing over the indices~\cite{Foini2019,Vallini2026,SM}.

\topic{Charge-resolved free cumulants}
We now apply the CCFETH ans\"atze to the $q$-point correlation function
\begin{equation}
  \mathcal F_{E,Q}^{(q)}(\vec t)
  =\langle\hat O_1(t_1)\hat O_2(t_2)\cdots\hat O_q(t_q)\rangle_{E,Q},
  \label{eq:correlation}
\end{equation}
where $\langle\cdots\rangle_{E,Q}$ denotes the average over the $D_{E,Q}$ eigenstates in a narrow window $\mathcal W_{E,Q}$ centered at energy $E$ in the $Q$ sector.
Here, $\hat O_a(t)=e^{i\hat Ht}\hat O_a e^{-i\hat Ht}$ and $\sum_a m_a=0$.
Inserting complete sets of eigenstates between the operators, we define the $q$th \emph{charge-resolved free cumulant} as the contribution from distinct indices~\cite{Pappalardi2022,Fritzsch2025},
\begin{equation}
  \begin{aligned}
    &\kappa_{E,Q}^{(q)}(\vec t)
    \equiv\frac{1}{D_{E,Q}}
    \sum_{\substack{i_1\in\mathcal W_{E,Q}\\i_2,\ldots,i_q}}^{\prime}
    \prod_{a=1}^q [O_a(t_a)]_{i_ai_{a+1}}\\
    &\quad
    =\int d^{q-1}\omega\,
    e^{i\vec\omega\cdot\vec t+S_{\rm av}-S(E,Q)}
    F_{\vec O}^{(q)}(e^+,\nu^+;\vec\omega,\vec m).
  \end{aligned}
\end{equation}
Here
the prime denotes that all $q$ indices are distinct with periodic boundary condition $i_{q+1}=i_1$, so $\omega_q=-\sum_{a=1}^{q-1}\omega_a$.
Since all intermediate charges are fixed by $Q$ and $\vec m$, we obtain the second line using Eq.~\eqref{eq:ccfeth} and replacing $\sum_{i_a}$ by $\int dE_{i_a}\,e^{S(E_{i_a},Q_{i_a})}$ for $a\geq2$.
Notice that the $q-1$ summations compensate the exponentially small factor in Eq.~\eqref{eq:ccfeth}, leaving a factor $e^{S_{\rm av}-S(E,Q)}$.
Although the charge densities of two consecutive eigenstates differ by $O(1/N)$, their entropy difference can be of order unity.
By introducing $\vec l_q=\left(\frac{q-1}{q},\frac{q-2}{q},\ldots,\frac1q\right)$~\cite{Pappalardi2022}, 
we have
$
S_{\rm av}-S(E,Q)
=-\beta\vec\omega\cdot\vec l_q
+\beta\mu\vec m\cdot\vec l_q
+O(N^{-1})
$, thus it can be equivalently written as
\begin{equation}
\label{eq:kappa}
\kappa_{E,Q}^{(q)}(\vec t)
=\int d^{q-1}\omega\,e^{i\vec\omega\cdot\vec t
-\beta(\vec\omega-\mu\vec m)\cdot\vec l_q}
F_{\vec O}^{(q)}(e,\nu;\vec\omega,\vec m)
\end{equation}
in thermodynamic limit.
For $q=2$, the thermal shift $e^{-\beta(\omega-\mu m)/2}$
is consistent with the Kubo--Martin--Schwinger (KMS) relation
in the grand canonical ensemble~\cite{Kubo1957,Martin1959,Haag1967}.
And Eq.~\eqref{eq:kappa} generalizes this thermal shift to arbitrary order.

\begin{figure}[!tbp]
  \centering
  \includegraphics[width=\columnwidth]{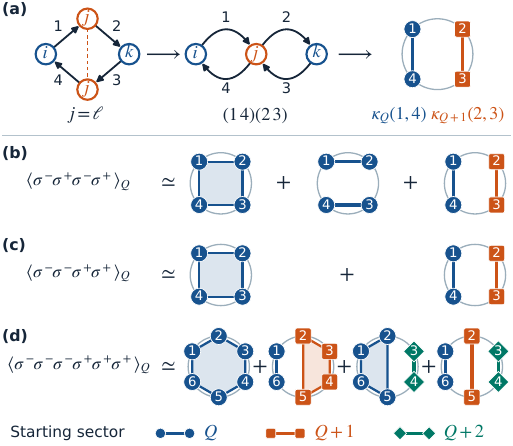}
  \caption{\label{fig:cumulants}Diagrammatic representation of the charge-resolved free cumulants.
  (a) Factorization of the diagram with $j=\ell$ in Fig.~\ref{fig:paths}(a).
  The two loops share the eigenstate $|j\rangle$ in the $Q+1$ sector.
  (b)--(d) Decomposition of four- and six-point correlation functions of $\hat\sigma_u^\pm$.
  The numbers label the operators at times $t_1,\ldots,t_q$ in order.
  Each colored line or shaded polygon in the non-crossing partitions represents a free cumulant.
  The color and shape of the numbered symbols indicate its starting charge sector.
  Note that there is intrinsic distinction between (b) and (c) in the presence of charge conservation. 
  }
\end{figure}

\begin{figure*}[t]
  \centering
  \includegraphics[width=\textwidth]{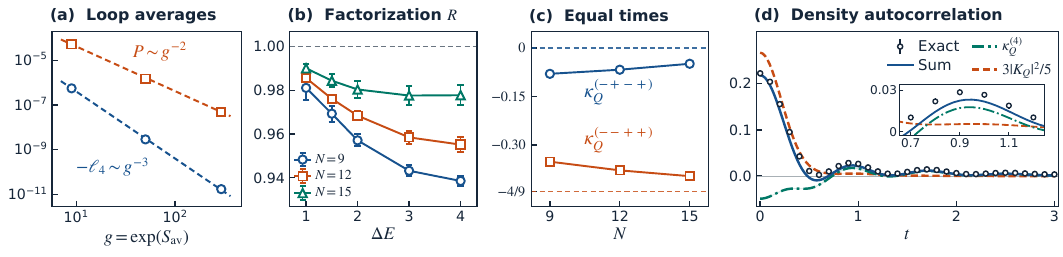}
  \caption{\label{fig:xxz}Numerical verification of the CCFETH in the random-field XXZ chain.
  (a) $-\ell_4$ and $P$ in Eq.~\eqref{eq:xxzloops} for $\Delta E=2$ and $N=9$, $12$, and $15$ from left to right. The dashed lines indicate the predicted scalings.
  (b) Ratio $R$ in Eq.~\eqref{eq:xxzratio} for different window widths.
  (c) Equal-time fourth-order free cumulants for the operator orderings in Eqs.~\eqref{eq:alt} and \eqref{eq:grouped}. The signs indicate the order of $\hat\sigma_u^\pm$. The dashed lines indicate the thermodynamic limits.
  (d) Density autocorrelation function for $N=15$ and its decomposition in Eq.~\eqref{eq:density}.
  The inset shows the peak near $t=0.9$. We average over $192$, $96$, and $24$ disorder realizations for $N=9$, $12$, and $15$, respectively. 
  Error bars denote one standard error.
  }
\end{figure*}

For the case with repeated indices, each non-crossing diagram factorizes into simple loops according to Eq.~\eqref{eq:ccfeth-factorization}.
For example, consider the four-point function in Fig.~\ref{fig:paths}(a) with $j=\ell$ and $i\ne k$.
As shown in Fig.~\ref{fig:cumulants}(a), the two loops $(1\,4)$ and $(2\,3)$ start from $|i\rangle$ and $|j\rangle$, respectively.
Summing over the eigenstate indices, we thus obtain the product of two second-order free cumulants $\kappa_{E,Q}(1,4)\kappa_{E,Q+1}(2,3)$.
Hence, for arbitrary $q$, each non-crossing partition $\rho$ of the eigenstate indices in Eq.~\eqref{eq:ccfeth-factorization} gives a non-crossing partition $\pi$ of the operators, with one block for each loop~\cite{Kreweras1972,Nica2006,Vallini2026}.
Neglecting the subleading contributions from crossing diagrams~\cite{SM}, we obtain
\begin{equation}
\label{eq:moment}
  \mathcal F_{E,Q}^{(q)}(\vec t)\simeq
  \sum_\pi\prod_{B\in\pi}\kappa_{E,Q_B}(B),
  \quad Q_B=Q-\sum_{a<a_1}m_a.
\end{equation}
Here, the summation runs over all non-crossing partitions $\pi$ satisfying $\sum_{a\in B}m_a=0$ for each block $B$.
For $B=(a_1,\ldots,a_r)$ with $a_1<\cdots<a_r$, $\kappa_{E,Q_B}(B)$ is the $r$th free cumulant of $\hat O_{a_1}(t_{a_1}),\ldots,\hat O_{a_r}(t_{a_r})$.
Notice that $Q_B$ is the charge of $|i_{a_1}\rangle$, i.e., the eigenstate from which the loop starts~\cite{Speicher1998,Benaych2009,Vallini2026}.

\topic{Examples}
As an example, we first consider $\hat O=\hat\sigma_u^+$ at infinite temperature.
For $\hat O=\hat\sigma_u^+$, applying Eq.~\eqref{eq:moment} to the two four-point functions in Fig.~\ref{fig:paths}(a) and (b) respectively, we obtain [see Fig.~\ref{fig:cumulants}(b),(c)]
\begin{align}
  &\langle\hat O^\dagger(t_1)\hat O(t_2)\hat O^\dagger(t_3)\hat O(t_4)\rangle_Q
  \simeq \kappa_Q(1,2,3,4)\nonumber\\
  &\quad+\kappa_Q(1,2)\kappa_Q(3,4)
  +\kappa_Q(1,4)\kappa_{Q+1}(2,3),\label{eq:alt}\\
  &\langle\hat O^\dagger(t_1)\hat O^\dagger(t_2)\hat O(t_3)\hat O(t_4)\rangle_Q
  \simeq \kappa_Q(1,2,3,4)\nonumber\\
  &\quad+\kappa_Q(1,4)\kappa_{Q+1}(2,3).\label{eq:grouped}
\end{align}
Here, the numbers refer to the operator positions in each equation.
The pairing $(1\,2)(3\,4)$ is absent in Eq.~\eqref{eq:grouped} since each pair carries a nonzero charge, 
which is an intrinsic difference from previous full ETH studies, thanks to the charge conservation. 
For the six-point function in Fig.~\ref{fig:cumulants}(d), the last diagram gives $\kappa_Q(1,6)\kappa_{Q+1}(2,5)\kappa_{Q+2}(3,4)$, involving three different charge sectors~\cite{SM}. 
Interestingly, at equal times the correlation function in Eq.~\eqref{eq:grouped} vanishes identically since $\hat O^2=0$.
However, $\kappa_Q(1,4)=1-Q/N$ and $\kappa_{Q+1}(2,3)=1-(Q+1)/N$.
Consequently, the fourth-order free cumulant in Eq.~\eqref{eq:grouped} approaches $-(1-\nu)^2$ for $Q/N\to\nu$, while that in Eq.~\eqref{eq:alt} vanishes~\cite{SM}.
This shows that, in the presence of charge conservation, two different operator orderings can give completely different fourth-order free cumulants, even at equal times, which is intrinsically different from the previous studies without additional symmetry. 

We further relate a real observable, the density autocorrelation function, to the higher-order charge-resolved free cumulants.
Denoting $K_Q(t)=\langle\hat O^\dagger(t)\hat O\rangle_Q$ and using the cyclic property of the trace, we have $\langle\hat O(t)\hat O^\dagger\rangle_{Q+1}=(d_Q/d_{Q+1})K_Q(-t)$.
Taking $t_1=t_2=t$ and $t_3=t_4=0$ in Eq.~\eqref{eq:alt} and using $\hat O^\dagger\hat O=1-\hat n_u$, we obtain
\begin{equation}
\label{eq:density}
  \langle\delta\hat n_u(t)\delta\hat n_u\rangle_Q
  \simeq\kappa_Q^{(4)}(t,t,0,0)
  +\frac{d_Q}{d_{Q+1}}|K_Q(t)|^2,
\end{equation}
where $\delta\hat n_u=\hat n_u-Q/N$.
The factor $d_Q/d_{Q+1}=(Q+1)/(N-Q)$ originates from the inner loop in Fig.~\ref{fig:cumulants}(a) and approaches $\nu/(1-\nu)$ in the thermodynamic limit~\cite{SM}.

\topic{Numerics}
We numerically test the CCFETH in a nonintegrable spin-$1/2$ XXZ chain with random fields~\cite{Pal2010,LuitzBarLev2016}.
We consider the Hamiltonian~\cite{Zhang2026}
\begin{equation}
\label{eq:xxz}
\hat H={}\sum_{j=1}^{N-1}\left(\hat\sigma_j^x\hat\sigma_{j+1}^x+
\hat\sigma_j^y\hat\sigma_{j+1}^y+
J_z\hat\sigma_j^z\hat\sigma_{j+1}^z\right)
+\sum_{j=1}^N h_j\hat\sigma_j^z .
\end{equation}
Here, we consider open boundary conditions and independently sample $h_j$ from the uniform distribution $[-W,W]$.
For $J_z\ne0$, the random fields break integrability while preserving the total charge $\hat Q=\sum_j\hat n_j$.
Here, $J_z=0.6$ and $W=1$, where the model within the chaotic regime~\cite{SM}. 

We first test the two CCFETH ans\"atze using the four-point function in Fig.~\ref{fig:paths}(b) with $\hat O=\hat\sigma_u^+$.
Since $Q_i=Q$, $Q_j=Q_\ell=Q+1$, and $Q_k=Q+2$, only $j$ and $\ell$ can coincide.
For $j\ne\ell$ and $j=\ell$, we calculate, respectively,
\begin{equation}
\label{eq:xxzloops}
\ell_4=\overline{O_{ji}^*O_{kj}^*O_{k\ell}O_{\ell i}},\qquad
P=\overline{|O_{ji}|^2|O_{kj}|^2}.
\end{equation}
We restrict all four energies to a window of width $\Delta E$ centered at $E=(E_Q+2E_{Q+1}+E_{Q+2})/4$, with $E_Q=\langle\hat H\rangle_Q$.
According to the definition of $S_{\rm av}$, we estimate $e^{S_{\rm av}}$ by $g=(D_{E,Q}D_{E,Q+1}^2D_{E,Q+2})^{1/4}/\Delta E$.
Notice that the loop visits the $Q+1$ sector twice.
As shown in Fig.~\ref{fig:xxz}(a), $\ell_4$ and $P$ scale approximately as $g^{-3}$ and $g^{-2}$, respectively, consistent with Eqs.~\eqref{eq:ccfeth} and \eqref{eq:ccfeth-factorization}.
To further test the factorization in Eq.~\eqref{eq:ccfeth-factorization}, we calculate
\begin{equation}
  R=\frac{\overline{|O_{ji}|^2|O_{kj}|^2}}
      {\overline{|O_{ji}|^2}\,\overline{|O_{kj}|^2}}
  \label{eq:xxzratio}
\end{equation}
for each disorder realization.
As shown in Fig.~\ref{fig:xxz}(b), $R$ approaches unity with increasing system size for all the window widths considered.
We further calculate the charge-resolved free cumulants at infinite temperature.
Here, we sum over distinct eigenstate indices in the corresponding charge sectors without restricting their energies.
For example, in Eq.~\eqref{eq:alt} we require both $i\ne k$ and $j\ne\ell$, while in Eq.~\eqref{eq:grouped} we only require $j\ne\ell$.
Figure~\ref{fig:xxz}(c) shows the equal-time fourth-order free cumulants in Eqs.~\eqref{eq:alt} and \eqref{eq:grouped}. 
For increasing system size $N$, it approaches the predicted values respectively.

Finally, we compare the density autocorrelation function calculated directly from $\delta\hat n_u$ with its free cumulant decomposition in Eq.~\eqref{eq:density}.
Notice that at half filling, $d_Q/d_{Q+1}$ approaches unity in the thermodynamic limit.
We thus choose $Q/N=1/3$, for which this factor approaches $1/2$.
We calculate the root-mean-square error of Eq.~\eqref{eq:density} over $0\le t\le3$ for each realization.
As shown in Fig.~\ref{fig:xxz}(d), the sum of the two contributions reproduces the initial decay, with a finite deviation near the first minimum.
While interestingly, the subsequent peak mainly originates from the fourth-order free cumulant (see Fig.~\ref{fig:xxz}(d) insert).
The excellent agreement between the exact result and the decomposition demonstrate that the CCFETH accurately captures the higher-order correlations in charge-conserved chaotic many-body systems.
Moreover, we also numerically verify the CCFETH on U(1)-conserving random circuit model~\cite{Jonay2024,Chang2025}, which has no energy conservation. We leave it in the End Matter (Appendix~\ref{app:circuit}) and Supplemental Materials~\cite{SM}. 

\topic{Discussion}
In this Letter, we propose the charge-conserving full ETH to systematically characterize correlations of arbitrary order among matrix elements of local operators in chaotic systems with a global $U(1)$ symmetry.
Using typicality arguments, we derive the entropy scaling and factorization properties of products of charge-changing matrix elements in a symmetry-preserving Haar ensemble.
The CCFETH thus provides a unified description of both the usual full ETH within a given symmetry sector and its generalization to the case with charge transfer between different sectors.
We further show how to decompose multipoint correlation functions in terms of charge-resolved free cumulants.
Interestingly, even for a multipoint function in a given charge sector, the free cumulants generally involve different charge sectors.
Moreover, we reveal that different orderings of the same operators can give rise to different sets of non-crossing partitions, which is an intrinsic distinction from the usual full ETH in the absence of charge conservation.
As an example, we show how the density autocorrelation function is related to the higher-order correlations of spin-flip operators.
We further numerically verify the CCFETH in a nonintegrable XXZ spin chain and a $U(1)$-conserving random circuit and find good agreement with our theoretical predictions.
Our results thus provide a general framework for understanding eigenstate thermalization of arbitrary order in charge-conserving systems and pave the way for studying higher-order correlations and information dynamics in systems with more general symmetries.

We conclude this work with a few remarks. 
First, it would be interesting to understand how charge diffusion~\cite{WangHydro2026} manifests itself in the free cumulants of charge-changing operators.
Second, it is natural to generalize the CCFETH to systems with non-Abelian symmetries, such as the SU(2) symmetry~\cite{Murthy2023}.
Finally, it would also be particularly interesting to propose a realistic protocol that enables experimental demonstration of the CCFETH theory. 
We leave these questions for future work.

\begin{acknowledgments}
\textit{Acknowledgments.} 
We thank Lei Feng, Shizhong Zhang, Pengfei Zhang, Yuke Zhang, Weijian Jin, and Yiran Huo for helpful discussions. This project is supported by NSFC under Grant No. 12604404, China Postdoctoral Science Foundation under Grant No. 2026M800561, Scientific Research Innovation Capability Support Project for Young Faculty under Grant No. ZYGXQNJSKYCXNLZCXM-I14, and HK GRF Grants No. 17306024, CRF Grants No. C7015-24GF and C4050-23GF, CRS\_HKU701/24, and a RGC Fellowship Award No. HKU RFS2223-7S03.
\end{acknowledgments}

\textit{AI Use Disclosure.} 
ChatGPT Codex was employed in parts of this work. 
GPT 5.6 Sol, 6.1 Sol are used in the developing the numerical simulation code, plotting schematic figures, and polishing language. 
We also use 6.3 Astra to check through all the results and replot.
The authors take full responsibility for the content of the publication.

\bibliography{ref}

\onecolumngrid
\begin{center}
  {\large\bfseries End Matter}
\end{center}
\twocolumngrid

\appendix
\renewcommand{\section}[1]{%
  \par\smallskip\refstepcounter{section}%
  \textit{Appendix~\thesection: #1}---\ignorespaces}

\setcounter{secnumdepth}{1}
\section{Cycles from repeated indices}
\label{app:cycles}
In this section, we show that the simple loops in Eq.~\eqref{eq:ccfeth-factorization} are given by the cycles of $\alpha_\rho^{-1}\gamma$.
For a given non-crossing partition $\rho$, we denote two consecutive positions in the same block by $a$ and $b=\alpha_\rho(a)$, with the positions understood in cyclic order.
Since $i_a=i_b$, the product
$(O_a)_{i_ai_{a+1}}\cdots(O_{b-1})_{i_{b-1}i_b}$
is itself cyclic.
Thus, in the decomposition into simple loops, $\hat O_{b-1}$ is followed by $\hat O_a$.
Using $\gamma(b-1)=b$, we have $a=\alpha_\rho^{-1}\gamma(b-1)$.
For an eigenstate appearing only once, $\alpha_\rho$ leaves its position unchanged.
Consequently, each cycle of $\alpha_\rho^{-1}\gamma$ gives the operators in one simple loop in their cyclic order.

For example, consider the four-point function in Fig.~\ref{fig:paths}(b) with $j=\ell$.
Since $|i\rangle$, $|j\rangle$, and $|k\rangle$ belong to the $Q$, $Q+1$, and $Q+2$ sectors, respectively, the only repeated index in $(i,j,k,j)$ is $j$.
We thus have
\begin{equation*}
  \rho=\{\{1\},\{2,4\},\{3\}\},\qquad \alpha_\rho=(2\,4).
\end{equation*}
With $\gamma=(1\,2\,3\,4)$, we obtain
\begin{equation*}
  \begin{array}{c|cccc}
    a & 1 & 2 & 3 & 4\\ \hline
    \gamma(a) & 2 & 3 & 4 & 1\\
    \alpha_\rho^{-1}(\gamma(a)) & 4 & 3 & 2 & 1
  \end{array}
\end{equation*}
and hence $\alpha_\rho^{-1}\gamma=(1\,4)(2\,3)$.
Here, $(1\,4)$ and $(2\,3)$ correspond to the two loops $i\to j\to i$ and $j\to k\to j$, respectively.
For $\hat O=\hat\sigma_u^+$ at equal times, we have
\begin{align*}
  O_{ji}^*O_{kj}^*O_{kj}O_{ji}&=|O_{ji}|^2|O_{kj}|^2,\\
  \overline{|O_{ji}|^2|O_{kj}|^2}
  &\simeq\overline{|O_{ji}|^2}\,\overline{|O_{kj}|^2}.
\end{align*}
The first line is exact for any given $i$, $j$, and $k$.
However, since the two loops share the eigenstate $|j\rangle$, the factorization in the second line holds only to leading order in the thermodynamic limit [see Eq.~\eqref{eq:ccfeth-correction}].
Notice that the two loops start from the $Q$ and $Q+1$ sectors, with mean charges $Q+1/2$ and $Q+3/2$, respectively.
Summing over $k$ first and then over $i$ and $j$, we obtain $\kappa_Q(1,4)\kappa_{Q+1}(2,3)$ in Eq.~\eqref{eq:grouped}.

Equation~\eqref{eq:ccfeth-factorization} also applies to the case with all $q$ eigenstate indices distinct.
In this case, $\rho=\{\{1\},\{2\},\ldots,\{q\}\}$ and $\alpha_\rho$ is the identity permutation.
Thus, $\alpha_\rho^{-1}\gamma=\gamma$, and the $q$ matrix elements form a single loop as in Eq.~\eqref{eq:ccfeth}.

\section{$U(1)$-conserving random circuit}
\label{app:circuit}
\begin{figure*}[t]
  \centering
  \includegraphics[width=\textwidth]{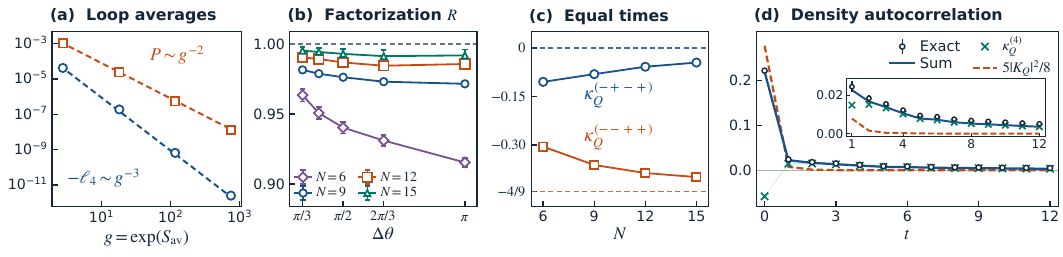}
  \caption{\label{fig:floquet}Same as Fig.~\ref{fig:xxz} for the $U(1)$-conserving random circuit.
  (a) $-\ell_4$ and $P$ for $\Delta\theta=\pi/2$ and (b) $R$ for different quasienergy window widths.
  (c) Equal-time fourth-order free cumulants for the two operator orderings.
  (d) Density autocorrelation function and its decomposition for $N=12$. The inset shows $t\geq 1$.
  We average over $512$, $256$, $128$, and $6$ independent circuits for $N=6$, $9$, $12$, and $15$, respectively.
  Error bars denote one standard error.}
\end{figure*}
We further test the CCFETH in a $U(1)$-conserving random circuit~\cite{Jonay2024,Chang2025} on an open spin-$1/2$ chain.
One period consists of four layers of two-site unitary gates acting alternately on the odd and even bonds.
In the two-site charge sectors $0$, $1$, and $2$, each gate takes the block diagonal form $e^{i\phi_0}\oplus U_1\oplus e^{i\phi_2}$.
Here, $\phi_0$ and $\phi_2$ are independently drawn from the uniform distribution on $[0,2\pi)$ and $U_1$ is Haar random in $U(2)$.
We sample the gates independently and repeat the same four layers in each period.

As in the XXZ model, we take $\hat O=\hat\sigma_u^+$ at $u=\lceil N/2\rceil$ and $Q/N=1/3$.
We diagonalize the Floquet operator $\hat U_F$ in the $Q$, $Q+1$, and $Q+2$ sectors of each circuit, with $\hat U_F|i\rangle=e^{-i\theta_i}|i\rangle$.
We divide $[0,2\pi)$ into windows of width $\Delta\theta$ and restrict the four quasienergies in Eq.~\eqref{eq:xxzloops} to the same window.
We calculate $\ell_4$, $P$, and $R$ in each window allowing both $j=\ell$ and $j\ne\ell$, and then average over windows and circuit realizations~\cite{SM}.
Since the mean density of quasienergies in the $Q$ sector is $d_Q/(2\pi)$, we take $g=(d_Qd_{Q+1}^2d_{Q+2})^{1/4}/(2\pi)$.
As shown in Fig.~\ref{fig:floquet}(a), $-\ell_4$ and $P$ scale approximately as $g^{-3}$ and $g^{-2}$, respectively.
For all the window widths considered, $R$ approaches unity with increasing system size [see Fig.~\ref{fig:floquet}(b)], consistent with Eq.~\eqref{eq:ccfeth-factorization}.
We further sum over distinct eigenstate indices without restricting the quasienergies.
As shown in Fig.~\ref{fig:floquet}(c), the equal-time fourth-order free cumulants approach the predicted values $0$ and $-4/9$ for the orderings $-+-+$ and $--++$, respectively.
Finally, we compare the density autocorrelation function calculated directly from $\delta\hat n_u(t)=\hat U_F^{-t}\delta\hat n_u\hat U_F^t$ with its free cumulant decomposition in Eq.~\eqref{eq:density}.
Here, $t$ denotes the number of periods.
As shown in Fig.~\ref{fig:floquet}(d), the sum of $\kappa_Q^{(4)}(t,t,0,0)$ and $(d_Q/d_{Q+1})|K_Q(t)|^2$ is in good agreement with the exact result.
Interestingly, $|K_Q(t)|^2$ decays rapidly, and after a few periods the density autocorrelation function is dominated by the fourth-order free cumulant [see the inset of Fig.~\ref{fig:floquet}(d)].

\section{Fluctuations and factorization}
\label{app:fluctuations}
In this section, we derive the entropy scaling of the fluctuation term in Eq.~\eqref{eq:ccfeth-factorization}.
For example, consider a product of $q$ matrix elements with only one repeated index $i_{r+1}=i_1$.
As discussed in Appendix~\ref{app:cycles}, cutting at $i_1$ gives two simple loops,
\begin{align*}
  L_1&=(O_1)_{i_1i_2}\cdots(O_r)_{i_ri_1},\\
  L_2&=(O_{r+1})_{i_1i_{r+2}}\cdots(O_q)_{i_qi_1}.
\end{align*}
Denoting the fluctuation of each product about its average by $\delta L_a=L_a-\overline{L_a}$, we have
\begin{equation*}
  \overline{L_1L_2}=\ell_r\ell_{q-r}
  +\overline{\delta L_1\delta L_2}.
\end{equation*}
Here, the two loops generally have different mean energies and mean charges.
For finite entropy differences, according to Eq.~\eqref{eq:ccfeth}, the first term scales as
\begin{equation*}
  e^{-(r-1)S_*}e^{-(q-r-1)S_*}=e^{-(q-2)S_*}.
\end{equation*}

To estimate the second term, we replace the second occurrence of $i_1$ by a distinct eigenstate index $i_1'$ in the same energy window of the same charge sector~\cite{Foini2019}.
Notice that $Q_{i_1'}=Q_{i_1}$, so that all the charge transfers remain unchanged.
The two loops now form a single loop with $q$ distinct eigenstates,
\begin{equation*}
  (O_1)_{i_1i_2}\cdots(O_r)_{i_ri_1'}
  (O_{r+1})_{i_1'i_{r+2}}\cdots(O_q)_{i_qi_1}.
\end{equation*}
According to Eq.~\eqref{eq:ccfeth}, its average is of order $e^{-(q-1)S_*}$.
Assuming that the same entropy scaling bounds the correlation between the fluctuations of the two loops~\cite{Foini2019}, we obtain
$\overline{\delta L_1\delta L_2}=O(e^{-(q-1)S_*})$.
For $q=4$ and $r=2$, this estimate is directly verified by the unitary Haar average in Eq.~\eqref{eq:ccfeth-correction}.
Notice that each product can still fluctuate appreciably about its own average.

More generally, for a non-crossing partition with $v$ distinct eigenstates, $\sum_c(q_c-1)=v-1$.
Joining two loops at a common eigenstate in the above manner increases the number of distinct eigenstates by one.
The Weingarten calculation~\cite{SM} gives $O(e^{-vS_*})=o(e^{-(v-1)S_*})$ for the fluctuation term in Eq.~\eqref{eq:ccfeth-factorization}.
Thus, after summing over the indices in the normalized trace, its contribution is $O(e^{-S_*})$ and vanishes in the thermodynamic limit.

\end{document}


\thispagestyle{empty}
\begin{center}
  {\large\bfseries Supplementary Information for \textquotedblleft Charge-Conserving Full Eigenstate Thermalization Hypothesis\textquotedblright\par}
  \vspace{9pt}
  Ning Sun$^{1,2,*}$\\[2pt]
  {\small\itshape
   $^1$Department of Physics, Fudan University, Shanghai 200438, China\\
   $^2$Department of Physics, The University of Hong Kong, Hong Kong, China\par}
  {\small (Dated: \today)\par}
  \vspace{7pt}
  \begin{minipage}{0.80\textwidth}
    \small\setlength{\parindent}{1em}
    \indent In this supplementary material, we present results for \smcontents.
  \end{minipage}
\end{center}

\begin{figure}[!ht]
 \centering
 \includegraphics[width=\linewidth]{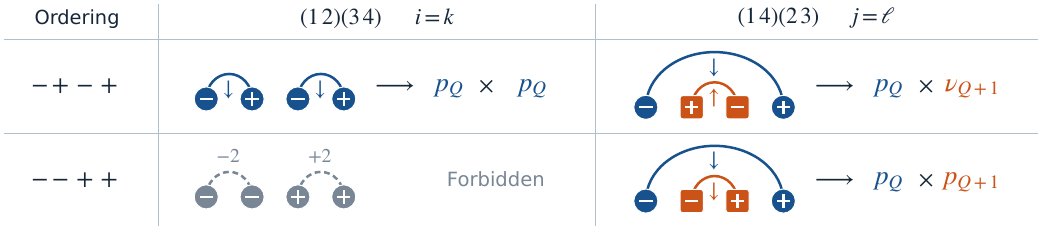}
 \caption{\label{fig:pairings}Equal-time pairings for the two operator orderings. The colors of the arcs indicate the starting charge sectors of the second-order free cumulants. The arrows denote the spin at site $u$ selected by $\hat O^\dagger\hat O$ or $\hat O\hat O^\dagger$. The dashed arcs indicate the pairing forbidden by charge conservation.}
\end{figure}

\suppnote{Equal-time fourth-order charge-resolved free cumulants}\label{note:four}
In this Note, we derive the equal-time fourth-order free cumulants of $\hat O=\hat\sigma_u^+$ and $\hat O^\dagger=\hat\sigma_u^-$ for the two operator orderings in Fig.~2(b) and (c) of the main text.
Figure~\ref{fig:pairings} shows the two pairings in Eqs.~(10) and (11) of the main text.

Consider a spin-$1/2$ chain with $\hat Q=\sum_{j=1}^N\hat n_j$, where $\hat n_j=(1+\hat\sigma_j^z)/2$.
At infinite temperature, the expectation value of an operator $\hat A$ in the $Q$ sector is $\langle\hat A\rangle_Q=\Tr_Q(\hat A)/d_Q$, with $d_Q=\binom NQ$.
For convenience, we denote $\nu_Q=Q/N$ and $p_Q=1-\nu_Q$.
Since $\hat O^\dagger\hat O=1-\hat n_u$ and $\hat O\hat O^\dagger=\hat n_u$, we have
\begin{equation}
 \langle\hat O^\dagger\hat O\rangle_Q
 =\frac{\binom{N-1}{Q}}{\binom NQ}=p_Q,\qquad
 \langle\hat O\hat O^\dagger\rangle_Q
 =\frac{\binom{N-1}{Q-1}}{\binom NQ}=\nu_Q .
 \label{eq:two}
\end{equation}
The two numerators count the configurations with the spin at site $u$ pointing down and up, respectively.
Since $\hat O$ and $\hat O^\dagger$ change the total charge, their one-point functions vanish and the two-point functions in Eq.~\eqref{eq:two} are precisely the second-order free cumulants.
By time translation invariance we take all four times to be zero.

\textit{Operator ordering $-+-+$.}
For the four-point function in Fig.~1(a), the charge sectors of $i$, $j$, $k$, and $\ell$ are $Q$, $Q+1$, $Q$, and $Q+1$, respectively.
Since $(1-\hat n_u)^2=1-\hat n_u$, we have
\begin{equation}
 \langle\hat O^\dagger\hat O\hat O^\dagger\hat O\rangle_Q
 =\langle(1-\hat n_u)^2\rangle_Q=p_Q .
 \label{eq:altmoment}
\end{equation}
For $i=k$, both loops start from the $Q$ sector. However, for $j=\ell$, the inner loop starts from the $Q+1$ sector.
Notice also that the operator order in the inner loop is reversed.
The two factorizations in Eq.~(10) thus give
\begin{align}
 \kappa_Q(1,2)\kappa_Q(3,4)
 &=\langle\hat O^\dagger\hat O\rangle_Q\langle\hat O^\dagger\hat O\rangle_Q=p_Q^2,\label{eq:disconnected}\\
 \kappa_Q(1,4)\kappa_{Q+1}(2,3)
 &=\langle\hat O^\dagger\hat O\rangle_Q\langle\hat O\hat O^\dagger\rangle_{Q+1}=p_Q\nu_{Q+1}.
 \label{eq:nested}
\end{align}
Denoting the equal-time fourth-order free cumulant by $\kalt$, we obtain for $N\to\infty$ and $Q/N\to\nu$
\begin{equation}
 \kalt=p_Q-p_Q^2-p_Q\nu_{Q+1}+o(1)
 \ \longrightarrow\ (1-\nu)-(1-\nu)^2-(1-\nu)\nu=0.
 \label{eq:altlimit}
\end{equation}
Here and below we assume $0<\nu<1$.
The difference $\nu_{Q+1}-\nu_Q=1/N$ vanishes in this limit.
At finite $N$, the factorization itself also has corrections, as we show in Supplementary Note~\ref{note:density}.

\textit{Operator ordering $--++$.}
For the four-point function in Fig.~1(b), the first and third eigenstates belong to the $Q$ and $Q+2$ sectors, respectively.
Consequently, $i=k$ is forbidden.
Equivalently, the first two operators carry a total charge $-2$, and the last two carry a total charge $2$.
For $j=\ell$, the inner loop still starts from the $Q+1$ sector. However, the second and third operators are now $\hat O^\dagger$ and $\hat O$, respectively.
We thus have
\begin{equation}
 \kappa_Q(1,4)\kappa_{Q+1}(2,3)
 =\langle\hat O^\dagger\hat O\rangle_Q\langle\hat O^\dagger\hat O\rangle_{Q+1}=p_Qp_{Q+1}.
 \label{eq:groupnested}
\end{equation}
Interestingly, $\hat O^2=0$ gives $\langle\hat O^\dagger\hat O^\dagger\hat O\hat O\rangle_Q=0$ identically.
According to Eq.~(11), the fourth-order free cumulant must therefore cancel the contribution in Eq.~\eqref{eq:groupnested} to leading order,
\begin{equation}
 \kgrp=-p_Qp_{Q+1}+o(1)\ \longrightarrow\ -(1-\nu)^2 .
 \label{eq:grouplimit}
\end{equation}
For example, at half filling the two terms in Eqs.~\eqref{eq:disconnected} and \eqref{eq:nested} both approach $1/4$, accounting for the full four-point function $1/2$.
For the ordering $--++$, the only allowed pairing also approaches $1/4$, while the full four-point function vanishes.
The two fourth-order free cumulants thus approach $0$ and $-1/4$, respectively.
For $Q/N=1/3$, they approach $0$ and $-4/9$, as shown in Figs.~3(c) and 4(c).

For the ordering $--++$, we can further check Eq.~\eqref{eq:grouplimit} at finite $N$.
Since the full four-point function vanishes and only $j=\ell$ is allowed for repeated indices, the sum over distinct indices is exactly the negative of the contribution with $j=\ell$.
Summing over $i$ and $k$ first and denoting $y_j=\langle j|\hat n_u|j\rangle$, we obtain
\begin{equation}
 \kgrp=-\frac{1}{d_Q}\sum_{j\in Q+1}\left(\sum_{i\in Q}|O_{ji}|^2\right)
 \left(\sum_{k\in Q+2}|O_{kj}|^2\right)
 =-\frac{1}{d_Q}\sum_{j\in Q+1}y_j(1-y_j)
 =-p_Qp_{Q+1}+\frac{d_{Q+1}}{d_Q}\Var_j(y_j).
 \label{eq:exactgroup}
\end{equation}
Here, we have used $\langle y_j\rangle_{j\in Q+1}=\nu_{Q+1}$ and $d_{Q+1}\nu_{Q+1}=d_Qp_Q$.
Thus, the correction to the factorized result is directly related to the fluctuations of the diagonal matrix elements of $\hat n_u$ in the $Q+1$ sector.

\suppnote{Free cumulant decomposition of the density autocorrelation function}\label{note:density}
In the main text, we show that the density autocorrelation function in the $Q$ sector involves matrix elements of $\hat\sigma_u^\pm$ between two different charge sectors.
Here, we derive Eq.~(12) and explain the origin of the factor $d_Q/d_{Q+1}$.

Taking $t_1=t_2=t$ and $t_3=t_4=0$ in Eq.~(10), we have
\begin{align}
 \langle\hat O^\dagger(t)\hat O(t)\hat O^\dagger\hat O\rangle_Q
 &=\langle(1-\hat n_u(t))(1-\hat n_u)\rangle_Q
 =p_Q^2+\langle\delta\hat n_u(t)\delta\hat n_u\rangle_Q,\label{eq:nmoment}\\
 \kappa_Q(1,2)\kappa_Q(3,4)&=\langle1-\hat n_u(t)\rangle_Q\langle1-\hat n_u\rangle_Q=p_Q^2 ,
 \label{eq:ncancel}
\end{align}
where $\delta\hat n_u=\hat n_u-Q/N$.
Thus, subtracting the disconnected part in Eq.~\eqref{eq:nmoment} precisely cancels the pairing $(1\,2)(3\,4)$.
For the other pairing $(1\,4)(2\,3)$, the two second-order free cumulants are
\begin{equation}
 \kappa_Q(1,4)=\langle\hat O^\dagger(t)\hat O\rangle_Q\equiv K_Q(t),\qquad
 \kappa_{Q+1}(2,3)=\langle\hat O(t)\hat O^\dagger\rangle_{Q+1}.
 \label{eq:nloops}
\end{equation}

\begin{figure}[!ht]
 \centering
 \includegraphics[width=\linewidth]{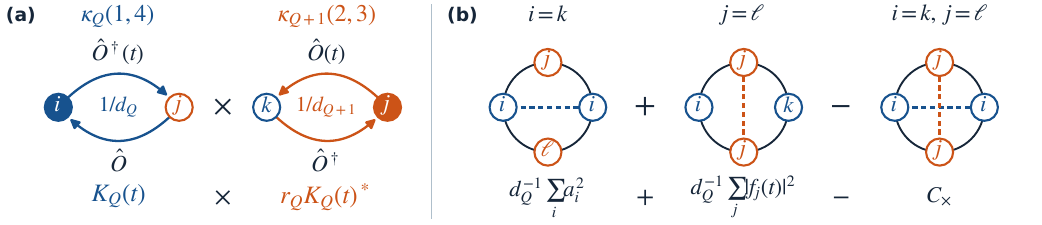}
 \caption{\label{fig:densloops}Free cumulant decomposition of the density autocorrelation function. (a) The two loops start from different charge sectors, giving different normalizations of the two traces. (b) The contributions with $i=k$ and $j=\ell$ both include the crossing diagram. Dashed lines connect equal eigenstate indices.}
\end{figure}

The two traces in Eq.~\eqref{eq:nloops} involve the same matrix elements in reversed order [see Fig.~\ref{fig:densloops}(a)].
Since $\hat O$ maps the $Q$ sector into the $Q+1$ sector, we have
\begin{align}
 \langle\hat O(t)\hat O^\dagger\rangle_{Q+1}
 &=\frac{1}{d_{Q+1}}\sum_{j\in Q+1}\sum_{i\in Q}
 \langle j|\hat O(t)|i\rangle\langle i|\hat O^\dagger|j\rangle\nonumber\\
 &=\frac{1}{d_{Q+1}}\Tr_Q[\hat O^\dagger\hat O(t)]
 =\frac{d_Q}{d_{Q+1}}\langle\hat O^\dagger(-t)\hat O\rangle_Q
 =\frac{d_Q}{d_{Q+1}}K_Q(t)^* .
 \label{eq:exchange}
\end{align}
In the last line, we have used time translation invariance and $K_Q(-t)=K_Q(t)^*$.
Consequently, Eq.~(10) gives
\begin{equation}
 C_Q(t)\equiv\langle\delta\hat n_u(t)\delta\hat n_u\rangle_Q
 \simeq\kappa_Q^{(4)}(t,t,0,0)+r_Q|K_Q(t)|^2,\qquad
 r_Q=\frac{d_Q}{d_{Q+1}}=\frac{Q+1}{N-Q}.
 \label{eq:density}
\end{equation}
Here, $\kappa_Q^{(4)}$ corresponds to the ordering $-+-+$.
Although the two charge densities differ by only $1/N$, the ratio $r_Q$ approaches $\nu/(1-\nu)$.
For example, at $t=0$, we have $K_Q(0)=p_Q$ and $r_Qp_Q^2=p_Q\nu_{Q+1}$.
Together with Eq.~\eqref{eq:altlimit}, this reproduces the equal-time variance $C_Q(0)=\nu_Q(1-\nu_Q)$ to leading order.
Replacing $r_Q$ by unity would give $4/9$ instead of $2/9$ at $\nu=1/3$ in the thermodynamic limit.

\textit{Finite-size corrections.}
To see which terms are neglected in Eq.~\eqref{eq:density}, consider $i,k$ in the $Q$ sector and $j,\ell$ in the $Q+1$ sector.
Denote
\begin{equation}
 x_{ji}=|O_{ji}|^2,\quad
 a_i=\sum_jx_{ji},\quad f_j(t)=\sum_i e^{i(E_i-E_j)t}x_{ji},\quad
 \CX=\frac{1}{d_Q}\sum_{ij}x_{ji}^2 .
 \label{eq:weights}
\end{equation}
In the four-point function in Eq.~\eqref{eq:nmoment}, the time-dependent phase is $e^{i(E_i-E_k)t}$.
The terms with $i=k$ and those with $j=\ell$ give $\sum_i a_i^2/d_Q$ and $\sum_j|f_j(t)|^2/d_Q$, respectively.
As shown in Fig.~\ref{fig:densloops}(b), the crossing diagram with both $i=k$ and $j=\ell$ is included twice and should be subtracted once.
Using $\sum_i a_i/d_Q=p_Q$ and $\sum_j f_j(t)/d_{Q+1}=r_Q K_Q(t)$, we thus obtain the exact identity
\begin{equation}
 C_Q(t)-\kappa_Q^{(4)}(t,t,0,0)-r_Q|K_Q(t)|^2
 =\Var_i(a_i)+\frac{1}{r_Q}\Var_j[f_j(t)]-\CX .
 \label{eq:residual}
\end{equation}
Here, the fourth-order free cumulant is the sum over distinct indices as in the main text, and $\Var(z)=\langle|z|^2\rangle-|\langle z\rangle|^2$ within the indicated sector.
For a Floquet system, we simply replace $E_i$ by the quasienergy $\theta_i$ and take integer $t$.

Interestingly, if $K_Q(t)$ decays rapidly while the density still relaxes slowly, the fourth-order free cumulant can dominate the density autocorrelation function.
This requires both $r_Q|K_Q(t)|^2$ and the correction in Eq.~\eqref{eq:residual} to be small compared with $C_Q(t)$.
In particular, the leading factorization at fixed $t$ need not describe the infinite-time average at finite $N$.

\suppnote{Diagrammatic expansion of the six-point functions}\label{note:six}
We now apply Eq.~(9) of the main text to the six-point functions of $\hat O^\pm=\hat\sigma_u^\pm$.
We denote $\hat O_a=\hat O^{s_a}(t_a)$ with $s_a=\pm$, and write $M_Q^{(s_1\cdots s_6)}=\langle\hat O_1\cdots\hat O_6\rangle_Q$.
Here, $i_a$ labels the eigenstate between $\hat O_{a-1}$ and $\hat O_a$, with $i_1$ in the $Q$ sector.
We label the operators by their positions in the correlation function as in the main text.

\begin{figure}[!ht]
 \centering
 \includegraphics[width=\linewidth]{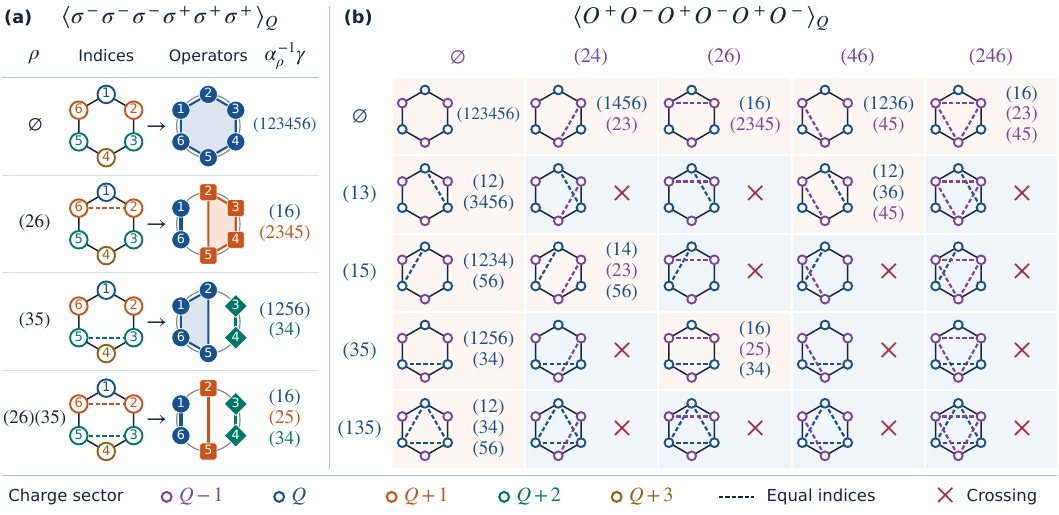}
 \caption{\label{fig:six}Diagrammatic expansion of the six-point functions for the orderings (a) $---+++$ and (b) $+-+-+-$. Open symbols denote the eigenstates $i_1,\ldots,i_6$ in clockwise order from the top. Dashed lines connect equal indices. The filled symbols in (a) denote the operators as in Fig.~2(d) of the main text. In (b), the rows and columns specify the repeated indices in the $Q$ and $Q-1$ sectors, respectively, with $\varnothing$ denoting distinct indices. The cycles give the operator positions in each free cumulant and their colors indicate the starting charge sectors. The crossing diagrams are marked by $\times$.}
\end{figure}

\textit{Operator ordering $---+++$.}
For the six-point function in Fig.~2(d) of the main text, the six eigenstates belong to the $Q$, $Q+1$, $Q+2$, $Q+3$, $Q+2$, and $Q+1$ sectors, respectively.
Thus, the only possible repeated indices are $i_2=i_6$ and $i_3=i_5$.
Together with the case of all distinct indices, the two individual identifications and their combination give the four diagrams in Fig.~\ref{fig:six}(a).
We obtain
\begin{align}
 M_Q^{(---+++)}
 &\simeq \kappa_Q(1,2,3,4,5,6)+\kappa_Q(1,6)\kappa_{Q+1}(2,3,4,5)\nonumber\\
 &\quad+\kappa_Q(1,2,5,6)\kappa_{Q+2}(3,4)
 +\kappa_Q(1,6)\kappa_{Q+1}(2,5)\kappa_{Q+2}(3,4).
 \label{eq:sixgrp}
\end{align}
Interestingly, at equal times, $M_Q^{(---+++)}$ vanishes identically since $(\hat O^-)^2=0$.
Both fourth-order free cumulants in Eq.~\eqref{eq:sixgrp} have the ordering $--++$.
According to Eq.~\eqref{eq:grouplimit}, each of the two products involving a fourth-order free cumulant approaches $-(1-\nu)^3$, while the last term approaches $(1-\nu)^3$.
Consequently, $\kappa_Q^{(---+++)}\to (1-\nu)^3$.

\textit{Operator ordering $+-+-+-$.}
In this case, $i_1,i_3,i_5$ belong to the $Q$ sector and $i_2,i_4,i_6$ belong to the $Q-1$ sector.
For each sector, the three indices can be all distinct, two of them can coincide, or all three can coincide.
We thus have $5\times5=25$ diagrams, among which $12$ are non-crossing [Fig.~\ref{fig:six}(b)].
For example, for $i_1=i_3$ and $i_4=i_6$ with the other indices distinct, we have $\alpha_\rho=(1\,3)(4\,6)$ and $\alpha_\rho^{-1}\gamma=(1\,2)(3\,6)(4\,5)$.
The corresponding contribution is $\kappa_Q(1,2)\kappa_Q(3,6)\kappa_{Q-1}(4,5)$.

At equal times, we denote $x=\langle\hat O^+\hat O^-\rangle_Q=\nu_Q$ and $y=\langle\hat O^-\hat O^+\rangle_{Q-1}=p_{Q-1}$.
Since $\hat O^+\hat O^-=\hat n_u$, we have $M_Q^{(+-+-+-)}=x$.
We denote $K_4=\kappa_Q^{(+-+-)}$ and $K_6=\kappa_Q^{(+-+-+-)}$.
By cyclicity, $\kappa_{Q-1}^{(-+-+)}=(d_Q/d_{Q-1})K_4=(y/x)K_4$.
Summing the non-crossing diagrams, we obtain
\begin{equation}
 x=K_6+3xK_4+3yK_4+x^3+3x^2y+xy^2+o(1).
 \label{eq:sixalt}
\end{equation}
Here, the six diagrams with one pair of repeated indices give $3xK_4+3yK_4$. The remaining five diagrams with repeated indices give products of three second-order free cumulants.
Since $K_4=x-x^2-xy+o(1)\to0$, Eq.~\eqref{eq:sixalt} gives
\begin{equation}
 \kappa_Q^{(+-+-+-)}\ \longrightarrow\ -\nu^2(1-\nu),\qquad
 \kappa_Q^{(-+-+-+)}\ \longrightarrow\ -(1-\nu)^2\nu .
 \label{eq:sixlimit}
\end{equation}
Here, we have used $d_Q\kappa_Q^{(-+-+-+)}=d_{Q+1}\kappa_{Q+1}^{(+-+-+-)}$, which follows from the cyclic property of the trace.
Thus, even when the equal-time fourth-order free cumulant vanishes, the sixth-order free cumulant remains finite.

\suppnote{Suppression of the crossing diagrams}\label{note:crossing}
In deriving Eq.~(9) of the main text, we have neglected the contributions from crossing diagrams~\cite{Foini2019,Pappalardi2022,Vallini2026}.
For a crossing partition $\rho$ with $v$ distinct eigenstates, the Haar average of the product of matrix elements is at most of order $e^{-vS_*}$ [see Supplementary Note~\ref{note:haar}].
For fixed energy windows and finite entropy differences, the summation over the $v$ eigenstate indices gives a factor of order $e^{vS_*}$.
Upon normalizing the trace by the dimension of the initial window, the contribution is thus $O(e^{-S_*})$.
Here, we further test the suppression of the crossing diagrams for the four- and six-point functions at equal times.

\begin{figure}[!ht]
 \centering
 \includegraphics[width=\linewidth]{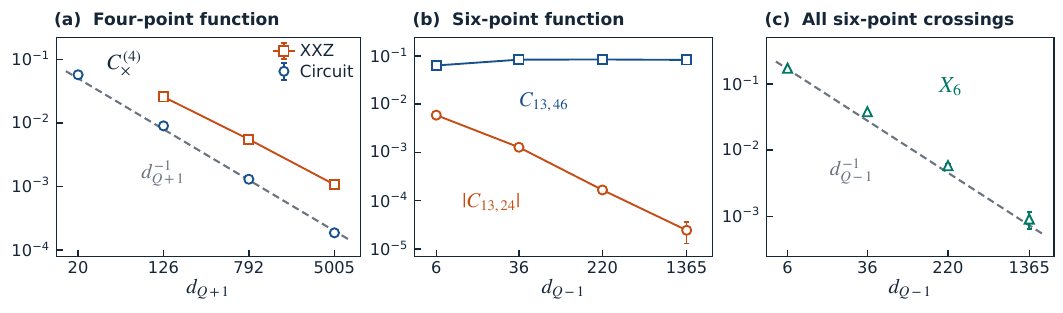}
 \caption{\label{fig:crossing}Numerical tests of the suppression of crossing diagrams at $Q/N=1/3$. (a) Fourth-order crossing contribution for the XXZ chain and the random circuit. (b) Crossing and non-crossing diagrams with four distinct eigenstates in the six-point function of the random circuit. (c) Sum of the absolute values of the $13$ crossing contributions. The dashed lines in (a) and (c) indicate $1/d_{Q+1}$ and $1/d_{Q-1}$, respectively. In (b) and (c), we average over $384$, $192$, $96$, and $6$ new circuit realizations for $N=6$, $9$, $12$, and $15$, respectively. Error bars denote one standard error.}
\end{figure}

\textit{Four-point function.}
The lowest-order crossing diagram corresponds to $i=k$ and $j=\ell$ in Fig.~1(c) of the main text.
For the ordering $-+-+$, its contribution is $C_{\times}^{(4)}\equiv\CX$ in Eq.~\eqref{eq:weights}.
We first calculate $\CX$ for independent Haar-random bases in the entire $Q$ and $Q+1$ sectors.
For a given $|i\rangle$ in the $Q$ sector, the Haar average of $|O_{ji}|^4$ over $|j\rangle$ is $2a_i^2/[d_{Q+1}(d_{Q+1}+1)]$.
Since $\hat O^\dagger\hat O=1-\hat n_u$ is a projector of rank $m=\binom{N-1}{Q}$, further averaging over $|i\rangle$ gives~\cite{Collins2006}
\begin{equation}
 \overline{a_i^2}=\frac{m(m+1)}{d_Q(d_Q+1)},\qquad
 \overline{\CX}=\frac{2m(m+1)}{d_Q(d_Q+1)(d_{Q+1}+1)}
 \sim \frac{2(1-\nu)^2}{d_{Q+1}} .
 \label{eq:haarx}
\end{equation}
We calculate $\CX$ for the random-field XXZ chain and the $U(1)$-conserving random circuit using the eigenstates in Figs.~3 and 4 of the main text.
As shown in Fig.~\ref{fig:crossing}(a), the crossing contribution decreases rapidly with increasing system size in both models.
For the XXZ chain, the matrix elements also depend on the energy difference, and the prefactor in Eq.~\eqref{eq:haarx} need not apply.

\textit{Six-point function.}
For the ordering $+-+-+-$ in Fig.~\ref{fig:six}(b), we denote by $C_\rho$ the contribution to the normalized trace with the repeated indices specified by $\rho$ and all the other indices distinct.
For example, consider the two diagrams $(13)(24)$ and $(13)(46)$.
Both diagrams involve two distinct eigenstates in each of the $Q$ and $Q-1$ sectors.
However, only the former is crossing.
Denoting $A_{ij}=\langle i|\hat\sigma_u^+|j\rangle$ for $i$ in the $Q$ sector and $j$ in the $Q-1$ sector, we introduce $w_{ij}=|A_{ij}|^2$, $r_i=\sum_jw_{ij}$, and $c_j=\sum_iw_{ij}$.
Using $AA^\dagger A=A$, we obtain
\begin{align}
 C_{13,24}&=\frac{1}{d_Q}\sum_{ij}\sum_{\substack{k\ne i\\ \ell\ne j}}
 w_{ij} A_{ij} A^*_{kj} A_{k\ell} A^*_{i\ell}
 =\frac{1}{d_Q}\sum_{ij}w_{ij}^2(1-r_i-c_j+w_{ij}),\nonumber\\
 C_{13,46}&=\frac{1}{d_Q}\sum_{ij}w_{ij}(r_i-w_{ij})(c_j-w_{ij}).
 \label{eq:crosssix}
\end{align}
Here, the two subtractions in the first line exclude $k=i$ and $\ell=j$, respectively, and the last term compensates for the double subtraction.
For the crossing diagrams with three or two distinct eigenstates, we have
\begin{equation}
 C_{135,24}=\frac{1}{d_Q}\sum_{ij}w_{ij}^2(r_i-w_{ij}),\qquad
 C_{13,246}=\frac{1}{d_Q}\sum_{ij}w_{ij}^2(c_j-w_{ij}),\qquad
 C_{135,246}=\frac{1}{d_Q}\sum_{ij}w_{ij}^3.
 \label{eq:crosssixlow}
\end{equation}
At equal times, the six crossing diagrams with four distinct indices all give $C_{13,24}$. The three terms in Eq.~\eqref{eq:crosssixlow} occur with multiplicities $3$, $3$, and $1$, respectively.
To exclude cancellations between different diagrams, we calculate
\begin{equation}
 X_6=\sum_{\rho\ {\rm crossing}} |C_\rho|
 =6|C_{13,24}|+3C_{135,24}+3C_{13,246}+C_{135,246}
 \label{eq:crossweight}
\end{equation}
for each realization of the random circuit before averaging over realizations.
Interestingly, the suppression of these six-point diagrams follows directly from that of the four-point diagram in the $Q-1$ sector.
Since $0\le w_{ij}\le r_i,c_j\le1$, we have $|1-r_i-c_j+w_{ij}|\le1$.
According to Eqs.~\eqref{eq:crosssix} and \eqref{eq:crosssixlow}, each crossing contribution is thus bounded by $\sum_{ij}w_{ij}^2/d_Q$, giving
\begin{equation}
 X_6\le\frac{13}{d_Q}\sum_{ij}w_{ij}^2
 =13\,\frac{d_{Q-1}}{d_Q}\,C_{\times}^{(4)}(Q-1).
 \label{eq:crossbound}
\end{equation}
Here, $C_{\times}^{(4)}(Q-1)$ denotes Eq.~\eqref{eq:weights} with the initial charge $Q$ replaced by $Q-1$.

We further numerically verify this result using an independent set of $U(1)$-conserving random circuits as in Appendix~B of the End Matter.
For each realization, we diagonalize the Floquet operator in the $Q$ and $Q-1$ sectors and calculate all $25$ contributions in Fig.~\ref{fig:six}(b).
As shown in Fig.~\ref{fig:crossing}(b), $C_{13,46}$ remains of order unity, while $|C_{13,24}|$ decreases rapidly with increasing system size.
Figure~\ref{fig:crossing}(c) shows that $X_6$ decreases approximately as $1/d_{Q-1}$, consistent with the vanishing of all $13$ crossing contributions in the thermodynamic limit.

\suppnote{Choice of parameters and numerical benchmarks for the random-field XXZ chain}\label{note:xxz}
In Fig.~3 of the main text, we numerically verify the CCFETH in the random-field XXZ chain~\cite{Zhang2026}.
Here, we explain the choice of $J_z$ and $W$ in Eq.~(13) and further calculate the infinite-time average of the density autocorrelation function.

\textit{Exact diagonalization.}
We consider open boundary conditions and independently sample $h_j$ from the uniform distribution $[-W,W]$.
We perform exact diagonalization in the $Q$, $Q+1$, and $Q+2$ sectors with $Q=N/3$.
For each disorder realization, we use the same random fields in all three sectors.
In the $\hat\sigma^z$ basis, the off-diagonal part of Eq.~(13) exchanges two antiparallel neighboring spins with matrix element $2$.
For example, for $N=15$, the dimensions of the three sectors are $3003$, $5005$, and $6435$, respectively.

\textit{Adjacent gap ratio.}
To determine the chaotic regime, we calculate the mean adjacent gap ratio in the middle half of each spectrum for different $J_z$ and $W$.
For the ordered eigenenergies $E_1<E_2<\cdots$ in a given charge sector, we denote
\begin{equation}
  s_i=E_{i+1}-E_i,\qquad
  r_i=\frac{\min(s_i,s_{i+1})}{\max(s_i,s_{i+1})}.
  \label{eq:gap}
\end{equation}
We first average $r_i$ within each sector and then average over the three sectors with equal weights.
Notice that levels belonging to different charge sectors can cross. Mixing the three spectra before calculating $r_i$ would thus change the level statistics.
We compare $\langle r\rangle$ with $0.5307$ for the Gaussian orthogonal ensemble (GOE) and $2\ln2-1\simeq0.3863$ for Poisson statistics~\cite{Atas2013}.

\begin{figure}[!ht]
 \centering
 \includegraphics[width=\linewidth]{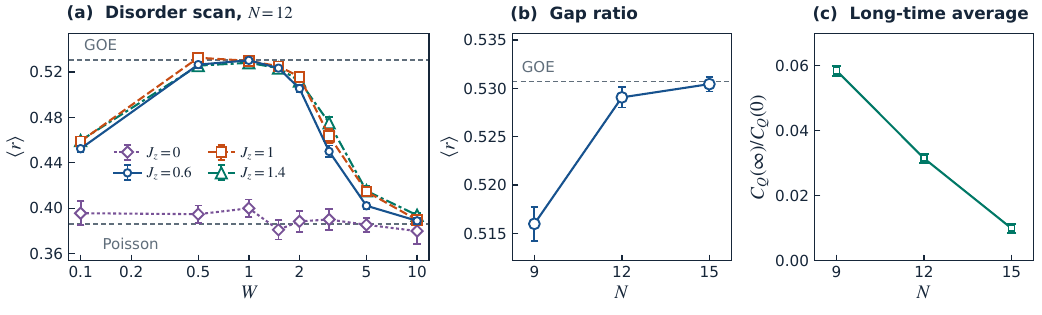}
 \caption{\label{fig:xxz}Numerical results for the random-field XXZ chain.
 (a) Mean adjacent gap ratio for $N=12$ at different $J_z$ and $W$. The dashed lines indicate the GOE and Poisson values.
 (b) Mean adjacent gap ratio and (c) normalized infinite-time density autocorrelation function for $J_z=0.6$ and $W=1$.
 The dashed line in (b) indicates the GOE value. In (b) and (c), we average over $192$, $96$, and $24$ disorder realizations for $N=9$, $12$, and $15$, respectively. Error bars denote one standard error.}
\end{figure}

We take $J_z=0$, $0.6$, $1$, and $1.4$ and $W=0.1$, $0.5$, $1$, $1.5$, $2$, $3$, $5$, and $10$.
For each choice of parameters we average over $48$ and $24$ disorder realizations for $N=9$ and $12$, respectively.
Figure~\ref{fig:xxz}(a) shows the results for $N=12$.
For $J_z=0.6$, the mean gap ratio is close to the GOE prediction at intermediate disorder strengths and decreases towards the Poisson value for strong disorder.
We thus choose $J_z=0.6$ and $W=1$.

For these parameters, we further calculate $\langle r\rangle$ using the disorder realizations of Fig.~3.
As shown in Fig.~\ref{fig:xxz}(b), the mean gap ratio approaches the GOE value with increasing system size.

\textit{Infinite-time density autocorrelation function.}
We further calculate the infinite-time average of $\langle\delta\hat n_u(t)\delta\hat n_u\rangle_Q$ at site $u=\lceil N/2\rceil$.
Inserting a complete set of eigenstates in the $Q$ sector and using the absence of degeneracies within this sector, we obtain
\begin{equation}
 C_Q(\infty)\equiv\lim_{T\to\infty}\frac{1}{T}\int_0^T\dd t\, C_Q(t)
 =\frac{1}{d_Q}\sum_{i\in Q}\left(\langle i|\hat n_u|i\rangle-\frac{Q}{N}\right)^2 .
 \label{eq:long}
\end{equation}
Since $a_i=1-\langle i|\hat n_u|i\rangle$, Eq.~\eqref{eq:long} also gives the first variance in Eq.~\eqref{eq:residual}.
As shown in Fig.~\ref{fig:xxz}(c), the infinite-time average normalized by $\langle(\delta\hat n_u)^2\rangle_Q$ decreases rapidly with increasing system size.
Here, the trace is over the entire $Q$ sector, while the gap ratios in Fig.~\ref{fig:xxz}(a) and (b) are calculated in the middle half of each spectrum.
These two quantities give consistent indications of the chaotic regime for the system sizes studied.

\suppnote{Additional numerical tests of the CCFETH in a \texorpdfstring{$U(1)$}{U(1)}-conserving random circuit}\label{note:circuit}
In Appendix~B of the End Matter, we consider a $U(1)$-conserving Floquet random circuit~\cite{Jonay2024}.
Here, we give the details of the numerical calculations and further study the second moment of the charge-changing matrix elements and the two factorizations in Fig.~1(c).

\textit{Numerical method.}
We use the same four layers of gates for all periods and all charge sectors of a given circuit.
To obtain the Floquet eigenstates, we diagonalize $e^{i\phi}\hat U_F+e^{-i\phi}\hat U_F^\dagger$ in each sector, with a random phase $\phi$.
For each eigenvector $|i\rangle$, we determine $\theta_i$ from $\langle i|\hat U_F|i\rangle$ and check $\hat U_F|i\rangle=e^{-i\theta_i}|i\rangle$.
In Fig.~4(a) and (b), we divide the quasienergy circle into $M$ equal windows, with $M=2,3,4,5,6$ and $\Delta\theta=2\pi/M$.
For each window, we require at least one state in each of the $Q$ and $Q+2$ sectors and two states in the $Q+1$ sector.
We calculate the ratio in Eq.~(15) before averaging over the windows and then over circuits.
In Fig.~4, we average over $512$, $256$, $128$, and $6$ independent circuits for $N=6$, $9$, $12$, and $15$, respectively.
For the time dependence in Fig.~4(d), we calculate $|K_Q(t)|^2$ separately for each circuit before averaging.

\begin{figure}[!ht]
 \centering
 \includegraphics[width=\linewidth]{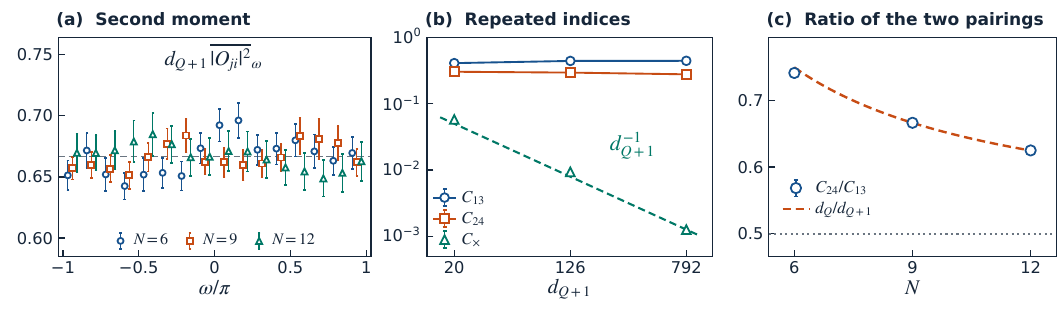}
 \caption{\label{fig:circuit}Additional numerical results for the $U(1)$-conserving random circuit.
 (a) Second moment in $16$ windows of width $\pi/8$. The dashed line indicates $2/3$. Symbols are slightly shifted horizontally for clarity.
 (b) Contributions with repeated indices to the equal-time four-point function for the ordering $-+-+$. The dashed line indicates $1/d_{Q+1}$.
 (c) Ratio $C_{24}/C_{13}$. The dashed and dotted lines indicate $d_Q/d_{Q+1}$ and $1/2$, respectively.
 We average over $384$, $192$, and $96$ independent circuits for $N=6$, $9$, and $12$, respectively. Error bars denote one standard error.}
\end{figure}

\textit{Second moment.}
For the additional calculations in Fig.~\ref{fig:circuit}, we independently sample a new set of circuits.
We take $\hat O=\hat\sigma_u^+$ at $u=\lceil N/2\rceil$ and $Q/N=1/3$ as in Fig.~4.
For $i$ in the $Q$ sector and $j$ in the $Q+1$ sector, we group $|O_{ji}|^2$ according to $\omega=\theta_j-\theta_i$ modulo $2\pi$ in $[-\pi,\pi)$.
Summing over all the matrix elements gives
\begin{equation}
  d_{Q+1}\frac{\sum_{ij}|O_{ji}|^2}{d_Qd_{Q+1}}
  =\frac{1}{d_Q}\Tr_Q(\hat O^\dagger\hat O)=1-\frac{Q}{N}.
  \label{eq:sumrule}
\end{equation}
Interestingly, multiplying $\hat U_F$ by $e^{i\lambda\hat Q}$ shifts all the quasienergy differences $\theta_j-\theta_i$ by $-\lambda$ without changing $|O_{ji}|^2$.
The single-site phase rotations can be absorbed into the last gate acting on each site, leaving the Haar distribution of the gates invariant.
Thus, upon averaging over circuits, all frequency windows are equivalent.
As shown in Fig.~\ref{fig:circuit}(a), $d_{Q+1}\overline{|O_{ji}|^2}$ is close to $2/3$ throughout the quasienergy circle.

\textit{Repeated eigenstate indices.}
For the ordering $-+-+$, denote the contributions with $i=k$, $j\ne\ell$ and with $j=\ell$, $i\ne k$ by $C_{13}$ and $C_{24}$, respectively.
Using Eq.~\eqref{eq:weights} at $t=0$, we obtain
\begin{equation}
 C_{13}=\frac{1}{d_Q}\sum_i\left(\sum_j x_{ji}\right)^2-\CX,\qquad
 C_{24}=\frac{1}{d_Q}\sum_j\left(\sum_i x_{ji}\right)^2-\CX,\qquad
 \CX=\frac{1}{d_Q}\sum_{ij}|O_{ji}|^4 .
 \label{eq:cross}
\end{equation}
Here, $\CX$ corresponds to $i=k$ and $j=\ell$ simultaneously.
As shown in Fig.~\ref{fig:circuit}(b), the two non-crossing contributions remain of order unity, while the crossing contribution decreases rapidly with increasing system size, consistent with Supplementary Note~\ref{note:crossing}.

According to Eqs.~\eqref{eq:disconnected} and \eqref{eq:nested}, the ratio $C_{24}/C_{13}$ is given to leading order by $\nu_{Q+1}/p_Q=d_Q/d_{Q+1}$.
As shown in Fig.~\ref{fig:circuit}(c), the numerical results agree well with the ratio of the two sector dimensions and approach $1/2$ with increasing system size.
Thus the same factor in Eq.~(12) can be directly seen from the two diagrams with repeated indices.

\suppnote{Typicality arguments for the CCFETH ans\"atze and the basics of Weingarten calculus}\label{note:haar}
In the main text, we propose two ans\"atze for the products of matrix elements of charge-changing operators.
Here, we derive the entropy scaling of a simple loop in Eq.~(3) and the leading factorization of loops sharing eigenstates in Eq.~(4).
We further derive the finite-dimensional correction in Eq.~(5) using typicality arguments~\cite{FoiniRotation2019,Pappalardi2022,Vallini2026}.

\clubpenalty=10000
\textit{Haar average in a given charge sector.}
Consider a narrow energy window $\mathcal W_{E,Q}$ in the $Q$ sector, with projector $\hat P$ and dimension $D$.
In a fixed orthonormal basis $\{|\mu\rangle\}$ of this window, we write
\begin{equation}
  |i\rangle=\sum_{\mu=1}^D U_{\mu i}|\mu\rangle,\qquad
  \int\dd U\, f(U)=\int\dd U\, f(VU)=\int\dd U\, f(UV),\qquad \int\dd U=1,
  \label{eq:haar}
\end{equation}
where $U$ is Haar random in $U(D)$ and $V$ is an arbitrary fixed unitary matrix.
We choose independent unitaries for disjoint windows and for different charge sectors.
Notice that two distinct eigenstates in the same window are two orthogonal columns of the \emph{same} unitary matrix.

For example, the first moment gives
\begin{equation}
  \overline{U_{\mu i}U^*_{\nu j}}=\frac{\delta_{\mu\nu}\delta_{ij}}{D},
  \qquad \overline{|i\rangle\langle i|}=\frac{\hat P}{D}.
  \label{eq:first}
\end{equation}
The Kronecker deltas follow from the invariance under left and right multiplications by diagonal unitary matrices, and the coefficient follows from $\sum_\mu|U_{\mu i}|^2=1$.
For the second moment, denote $\hat p_i=|i\rangle\langle i|$ and the operator interchanging the two copies of the window by $\hat F$.
Unitary invariance allows only the identity $\hat I$ and $\hat F$ in $\overline{\hat p_i\otimes\hat p_j}$.
Taking the trace with $\hat I$ and $\hat F$ gives $1$ and $\delta_{ij}$, respectively.
Consequently,
\begin{equation}
 \overline{\hat p_i\otimes\hat p_i}=\frac{\hat I+\hat F}{D(D+1)},\qquad
 \overline{\hat p_i\otimes\hat p_j}=\frac{\hat I-\hat F/D}{D^2-1},\qquad i\ne j .
 \label{eq:second}
\end{equation}

\textit{Distinct eigenstate indices.}
We first consider $q$ distinct eigenstates belonging to $q$ different windows.
Denoting the projector and dimension of the window of $|i_a\rangle$ by $\hat P_a$ and $D_a$, we obtain from Eq.~\eqref{eq:first}
\begin{equation}
 \ell_q=\overline{\Tr(\hat p_{i_1}\hat O_1\cdots\hat p_{i_q}\hat O_q)}
 =\frac{\Tr(\hat P_1\hat O_1\cdots\hat P_q\hat O_q)}{D_1\cdots D_q}.
 \label{eq:independent}
\end{equation}
Since $\hat P_a\hat O_a\hat P_{a+1}$ vanishes unless $Q_{i_a}-Q_{i_{a+1}}=m_a$, we recover the selection rule $\Delta_{\vec Q,\vec m}$ in Eq.~(3).
For fixed window widths and finite energy and charge transfers in the bulk of the spectrum, the entropy differences are of order unity.
Thus, $D_1\cdots D_q$ is of order $e^{qS_{\rm av}}$, while the trace is at most of order $e^{S_{\rm av}}$ for bounded local operators.
This gives the factor $e^{-(q-1)S_{\rm av}}$ in Eq.~(3).

For two distinct eigenstates in the same window, the average also involves the second term in Eq.~\eqref{eq:second}.
For example, consider two charge-preserving operators $\hat A$ and $\hat B$ restricted to this window.
Using the second equality in Eq.~\eqref{eq:second}, we obtain
\begin{equation}
 \overline{A_{ij}B_{ji}}=\frac{\Tr(\hat A\hat B)-\Tr(\hat A)\Tr(\hat B)/D}{D^2-1},\qquad i\ne j .
 \label{eq:same}
\end{equation}
Compared with Eq.~\eqref{eq:independent}, the additional trace is accompanied by a factor $1/D$.
Interestingly, both terms can contribute to the leading order, and for $\hat A=\hat I$ they cancel exactly.

\textit{Weingarten calculus.}
For arbitrary order $n$, we use the unitary Weingarten formula~\cite{Collins2006},
\begin{equation}
  \overline{\prod_{a=1}^n U_{y_a j_a}U^*_{x_a i_a}}
  =\sum_{\sigma,\tau\in S_n}\Wg_D(\sigma^{-1}\tau)
    \prod_{a=1}^n\delta_{x_a,y_{\sigma(a)}}\delta_{i_a,j_{\tau(a)}} .
  \label{eq:wg}
\end{equation}
Here, $S_n$ denotes the permutation group.
For $D\geq n$, the matrix with entries $\Wg_D(\sigma^{-1}\tau)$ is the inverse of the matrix with entries $D^{\#(\sigma^{-1}\tau)}$, where $\#(\pi)$ is the number of cycles of $\pi$, including fixed points.
For example, for $n=2$, the diagonal and off-diagonal entries of the latter matrix are $D^2$ and $D$.
Inverting this two-by-two matrix gives $\Wg_D(\Id)=1/(D^2-1)$ and $\Wg_D((1\,2))=-1/[D(D^2-1)]$, in agreement with Eq.~\eqref{eq:second}.
For fixed $n$ and large $D$, we have~\cite{Collins2006}
\begin{equation}
 \Wg_D(\pi)=D^{-n-|\pi|}\left[\prod_{c\in\mathrm{cycles}(\pi)}
 (-1)^{|c|-1}\mathrm{Cat}_{|c|-1}+O(D^{-2})\right],
 \qquad \mathrm{Cat}_k=\frac{1}{k+1}\binom{2k}{k}.
 \label{eq:wglarge}
\end{equation}
Here, $|\pi|=n-\#(\pi)$ is the minimum number of transpositions needed to obtain $\pi$ from the identity, and $|c|$ denotes the number of positions in the cycle $c$.

\textit{Repeated eigenstate indices.}
We now apply Eq.~\eqref{eq:wg} separately to each window $w$ visited by the cyclic product.
Denote its dimension by $D_w$ and the number of visits by $n_w$.
Let $G$ be the group of permutations interchanging positions within the same window and $H_\rho$ the subgroup interchanging positions with the same eigenstate index.
For $i_{q+1}=i_1$ and $\gamma=(1\,2\cdots q)$, we have
\begin{equation}
 \overline{\prod_{a=1}^q(O_a)_{i_ai_{a+1}}}_{\rho}
 =\sum_{\sigma\in G,\ \tau\in H_\rho}
 \left[\prod_w\Wg_{D_w}\big((\sigma^{-1}\tau)|_w\big)\right]
 \Tr_{\sigma^{-1}\gamma}(\hat P_1\hat O_1,\ldots,\hat P_q\hat O_q).
 \label{eq:permutations}
\end{equation}
Here, $(\sigma^{-1}\tau)|_w$ denotes the restriction to the $n_w$ positions in $w$, and $\Tr_\pi$ gives one trace for each cycle of $\pi$, with the operators ordered along the cycle.
To see why $\sigma^{-1}\gamma$ appears, write the matrix element of $\hat O_a$ in the fixed basis as $(O_a)_{x_a y_{\gamma(a)}}$.
The first Kronecker delta in Eq.~\eqref{eq:wg} gives $y_{\gamma(a)}=x_{\sigma^{-1}\gamma(a)}$, while the second requires $i_a=i_{\tau(a)}$.

Taking $D=e^{S_*}$, all $D_w$ are of order $D$.
Each trace contributes at most one power of $D$.
Consequently, a term in Eq.~\eqref{eq:permutations} is at most of order $D^{-|\sigma^{-1}\gamma|-|\sigma^{-1}\tau|}$.
For $v$ distinct eigenstates we have
\begin{equation}
 |\sigma^{-1}\gamma|+|\sigma^{-1}\tau|
 \ \geq\ |\tau^{-1}\gamma|\ \geq\ q-1-|\tau|\ \geq\ v-1 .
 \label{eq:bound}
\end{equation}
The first two inequalities follow from the triangle inequality and the last one from $\#(\tau)\geq v$.
For all distinct indices, $v=q$ and $\tau=\Id$, recovering the entropy scaling in Eq.~(3) also for shared windows.
The smooth dependence of $F_{\vec O}^{(q)}$ on its arguments is a further assumption of the CCFETH.

The leading contribution of order $D^{-(v-1)}$ requires all the inequalities in Eq.~\eqref{eq:bound} to be saturated.
First, $\tau$ must have one cycle for each block of $\rho$.
Moreover, $|\tau|+|\tau^{-1}\gamma|=q-1$.
Going from $\gamma$ to the identity in $q-1$ transpositions, each transposition has to split one cycle into two, preserving the cyclic order within each of them.
Thus, $\rho$ must be non-crossing and $\tau=\alpha_\rho$~\cite{Nica2006}.
For a crossing partition, at least one inequality is strict. The average is then $O(D^{-v})$, giving at most $O(D^{-1})$ after summing over the indices and normalizing the trace, as discussed in Supplementary Note~\ref{note:crossing}.

For a non-crossing partition, denote $\eta=\alpha_\rho^{-1}\gamma$ and $\pi=\alpha_\rho^{-1}\sigma$.
The remaining equality reads $|\pi|+|\pi^{-1}\eta|=|\eta|$.
By the same argument, $\pi$ only splits the cycles of $\eta$, and the splittings can be chosen independently in each cycle.
Each cycle of $\eta$ visits distinct eigenstates and gives precisely one simple loop, as illustrated in Appendix~A of the End Matter.
The trace in Eq.~\eqref{eq:permutations} and the leading coefficient in Eq.~\eqref{eq:wglarge} both factorize over these loops, even when different loops visit the same window.
Summing the leading terms within each loop gives
\begin{equation}
 \overline{\prod_{a=1}^q(O_a)_{i_ai_{a+1}}}_{\rho}
 =\prod_{c\in\mathrm{cycles}(\alpha_\rho^{-1}\gamma)}
 \ell_{q_c}(\vec E_c,\vec Q_c;\vec O_c)+O(D^{-v}),
 \qquad \sum_c(q_c-1)=v-1 .
 \label{eq:fact}
\end{equation}
Notice that each loop returns to its starting charge sector. Consequently, the charge transfers within each loop separately sum to zero.

\textit{Finite-dimensional correction.}
For example, consider Fig.~1(b) of the main text.
We first fix $|i\rangle$ and $|k\rangle$ in the $Q$ and $Q+2$ sectors, respectively, and average over $|j\rangle$ and $|\ell\rangle$ in the same window of dimension $D$ in the $Q+1$ sector.
Denoting the projector onto this window by $\hat P$, we introduce
\begin{equation}
 |a\rangle=\hat P\hat O|i\rangle,\qquad |b\rangle=\hat P\hat O^\dagger|k\rangle,\qquad
 T=\langle a|a\rangle\langle b|b\rangle,\qquad C=|\langle a|b\rangle|^2 .
 \label{eq:ab}
\end{equation}
For $j=\ell$, we obtain from Eqs.~\eqref{eq:first} and \eqref{eq:second}
\begin{equation}
 P=\overline{|O_{ji}|^2|O_{kj}|^2}=\frac{T+C}{D(D+1)},\qquad
 \overline{|O_{ji}|^2}\,\overline{|O_{kj}|^2}=\frac{T}{D^2}.
 \label{eq:repeated}
\end{equation}
We further relate $P$ to the average $\ell_4$ with $j\ne\ell$.
Summing $O_{ji}^*O_{kj}^*O_{k\ell}O_{\ell i}$ over $\ell$ in the window gives $\langle a|j\rangle\langle j|b\rangle\langle b|a\rangle$.
Averaging over $j$ then gives
\begin{equation}
 P+(D-1)\ell_4=\frac{C}{D},\qquad
 \ell_4=\frac{C-T/D}{D^2-1},\qquad
 P-\frac{T}{D^2}=\frac{D-1}{D}\ell_4 .
 \label{eq:finite}
\end{equation}
Since $|i\rangle$ and $|k\rangle$ belong to different charge sectors, we can further average over them independently, giving Eq.~(5) of the main text.
This equality is exact for the unitary Haar ensemble. For the physical systems in Figs.~3 and 4 we test the leading factorization in Eq.~(4).

\bibliographystyle{apsrev4-2}
\bibliography{suppl}